\documentclass[%
 reprint,
 amsmath,amssymb,
 aps,
 pre,
]{revtex4-2}

\usepackage{graphicx}
\usepackage{dcolumn}
\usepackage{bm}
\usepackage{amsmath}

\usepackage{color}

\newcommand{\change}[1]{\textcolor{black}{#1}}

\usepackage{subcaption}

\newcommand{\fb}{\vec{f}_{\rm b}}
\newcommand{\fp}{\vec{f}_{\rm p}}
\newcommand{\fdb}{\vec{f}_{\rm db}}
\newcommand{\fdp}{\vec{f}_{\rm dp}}
\newcommand{\fdg}{\vec{f}_{\rm dg}}
\newcommand{\kb}{k_{\rm b}}
\newcommand{\kp}{k_{\rm p}}
\newcommand{\gb}{\gamma_{\rm b}}
\newcommand{\gp}{\gamma_{\rm p}}
\newcommand{\gglob}{\gamma_{\rm g}}
\newcommand{\req}{r_{\rm eq}}
\newcommand{\rvec}{\vec{r}}
\newcommand{\rhat}{\hat{r}}

\newcommand{\vrvec}{\vec{v}_{\rm r}}
\newcommand{\Xvec}{\vec{X}}
\newcommand{\phiL}{\phi_{\rm l}}
\newcommand{\phiJ}{\phi_{\rm j}}
\newcommand{\Np}{N_{\rm n}}
\newcommand{\Vg}{V_{\rm g}}
\newcommand{\vwall}{v_{\rm w}}
\newcommand{\vs}{v_{\rm s}}
\newcommand{\czero}{c_{\rm 0}}
\newcommand{\Pzero}{P_{\rm 0}}

\newcommand{\tW}{t_{\rm W}}
\newcommand{\lW}{l_{\rm W}}

\newcommand{\Ppeak}{P_{\rm peak}}

\newcommand{\Vpeak}{v_{\rm peak}}

\begin{document}

\preprint{APS/123-QED}

\title{Shock Behavior in 3D Non-Convex Granular Materials}

\author{Jibril B. Coulibaly}
\author{Joel T. Clemmer}
\author{Robert Buarque de Macedo}
\email{Corresponding author: rabuarq@sandia.gov}
\affiliation{Sandia National Laboratories, Albuquerque, New Mexico 87185, USA}

\date{\today}

\begin{abstract}
We numerically investigate shock propagation in granular materials composed of spherical and non-convex cross-shaped grains with the motive of designing granular shock absorbers.
We leverage a bonded particle method to simulate elastic deformation and non-spherical 3D grain morphologies. 
Packings of jammed grains compressed across a range of pressures are impacted at various speeds to study shock propagation.
We find that shock speed is highly pressure- and shape-dependent, with shocks traveling slower in cross-shaped grains. 
Surprisingly, faster shocks experience greater attenuation across  grain morphologies given constant shock energy. 
Further, we find the maximum pressure transmitted through a section of material composed of cross-shaped grains is less than that of spherical grains.
Such results suggest engineered non-convex granular materials can provide better shock absorption capabilities over more traditional spherical grains. 
The methods developed in this report can rapidly test the shock-absorption capability of arbitrary grain shapes. 
\end{abstract}

\maketitle


\section{\label{sec:intro} Introduction}

A granular material is any collection of \change{macroscopic} discrete, solid particles or grains. 
Granular materials have seen wide engineering applications such as ball bearings, pharmaceuticals, sand-based construction material among many others.
One important application of granular materials is shock absorption. 
Sand has been used as a shock absorber for over a hundred years as military fortification \citep{bacdon1971development} and granular materials such as packing peanuts or shredded paper are commonly encountered examples in shipping.
More recently, brown sugar has been shown to be functional as a shock absorber \cite{osti_1497361}.
In practice, granular shock absorbers can be used to encapsulate any sensitive structure or component; protecting it from damaging impacts and vibrations.
Unlike non-granular shock absorbers such as metallic foams and honeycombs, elastomers or epoxy molds, which can be difficult to insert, challenging to adjust shapes, and cause large internal stresses during curing, a granular-material based system can be simply poured around the component without causing high stresses and can be just as easily removed \citep{nakamura1993thermal}.


Granular materials exhibit unique physics under shock, such as a continuous decrease in the speed of sound with decreasing pressure a looser packing \cite{Gomez_2012_PRE, Gomez_2012_PRL}.
This suggests that one could engineer a granular material for optimal shock absorption by controlling the packing characteristics.
A powerful technique to control packing is via grain morphology \cite{macedo2023shape}.  
Studies of engineered granular materials have demonstrated that introducing non-convex grain shapes can introduce new macroscopic behavior. 
For instance, grains shaped like stars, staples, or hooks can entangle and introduce tensile strength and stability \citep{keller2016aleatory, wang2021structured, karapiperis2022stress}. 
Nevertheless, such engineering requires an increased understanding of the relationship between grain morphology, material packing and particulate shock physics.


Shock in granular materials has been studied using a range of experimental and computational techniques. 
Earlier experimental work has demonstrated that shock attenuation is dependent on the granular material's particle characteristics \citep{britan1997mechanism}.
Later, 2D numerical simulations of shock waves through disk-shaped particles showed that wave amplitude decayed as a power-law function of distance \citep{Somfai_2005}.
Building on this work, more recent numerical studies considered the impact of particle morphology on shock propagation, finding that higher aspect ratio particles transmitted a wider range of frequencies in superquadratic particle shapes \citep{Tang_Yang_2021}. 
Nevertheless, this study only considered convex grains which cannot interlock and rigid particles that cannot store energy through bulk deformation. 
The work of \citet{seo2024weak} investigated shock waves propagating through table salt using both experiments and mesoscopic 2D continuum hydrocode simulations. 
This work also considered non-spherical, square-shaped particles.
Unlike most numerical work which uses the discrete element method under an assumption of nearly rigid particles, the continuum framework was able to explicitly simulate particle deformation. 
This work studied shock compaction thickness, defined as the distance between the elastic shock precursor that precedes the shock and the compaction end with shock compacted particles under consistent pressure. 
They found thickness reduced with impact velocity.

The present study combines the two lines of research on granular morphology and shock behavior by quantifying the shock propagation and attenuation of highly non-convex elastic 3D particles in comparison to spherical grains.
A bonded particle model (BPM) simulation methodology is outlined in Sec. \ref{sec:materials_methods}, followed by details of sample preparation and impact loading.
\change{BPM allows modeling of aspherical particles, as well as internal elastic deformation.}
We examine the results, in particular how shock speed and attenuation varies across particle morphology, applied pressure and impact speed in Sec. \ref{sec:results}.
\change{Specifically, our study focuses on shock attenuation due to dispersion rather than dissipation.}
Finally, we summarize the findings of the study and suggest future work in Sec. \ref{sec:conclusions}. 
The methods developed in this paper provide a framework for rapidly predicting the shock absorption capabilities of arbitrary particle shapes in 3 dimensions - forging a route for topology optimization of granular shock absorbers.  

\section{\label{sec:materials_methods} Methods}

\subsection{\label{sec:sub:materials_methods:bpm} Bonded Particle Modeling}

The computational investigation employs a bonded particle model (BPM) as described by, e.g., Ref. \cite{Clemmer_2024}. 
Each solid body in the granular material is represented as a set of computational elements or nodes of mass $m$ %
connected by bonds.
Each node has a translational position and velocity.
This approach allows one to model extreme deformation loading, otherwise difficult to model using rigid-particle discrete element method (DEM), and arbitrary grain shapes.
\newline

For any two bonded nodes with branch vector $\rvec$ (the vector connecting the node positions), the attractive/repulsive force exerted on the nodes by the bond is:
\begin{equation}
\change{\fb = -\kb (r - r_{\mathrm{eq}})  \hat{r}}
\label{eq:fb}
\end{equation}
with $\kb$ the bond stiffness, $\req$ the equilibrium length, $r=\|\rvec\|$ the current length, $\rhat = \rvec/r$ the unit branch vector, and $\varepsilon = r/\req - 1$ the bond strain. 

Nodes not connected by a bond, i.e., belonging to different grains, are subject to the following repulsive pairwise interactions:
\begin{equation}
\fp = \rhat \left \{
\begin{array}{ccl}
-\kp (r - d) & \rm if & r \leq d \\
0 & \rm if & r > d \\
\end{array} \right.
\label{eq:fp}
\end{equation}
with $\kp$ the pair stiffness, and $d$ the cutoff distance (or node diameter). 
The pair stiffness is chosen as $\kp = 4 \kb$ to prevent interpenetration of the nodes without resorting to non-linear interaction forces.
\change{Note that this contact model does not include friction between the nodes, however, a non-dissipative resistance to relative tangential motion between the grains emerges from geometric roughness.}

\change{When preparing packings, dissipative terms are used.
These} dissipative drag forces apply to both bonded and non-bonded interactions:
\begin{equation}
\left \{
\begin{array}{rcl}
\fdb & = & -\gb \vrvec  \\
\fdp & = & -\gp \vrvec \\
\end{array} \right.
\label{eq:fd}
\end{equation}
where $\gb$ and $\gp$ are the bond and pair viscosity parameter, respectively, and $\vrvec = \dot{r} \rhat$ is the relative velocity in the radial direction \citep{groot1997dissipative}.
Similarly, global damping may also be used to remove excess kinetic energy out of the system:
\begin{equation}
\fdg  =  -\gglob \vec{v}
\label{eq:fd_glob}
\end{equation}
with $\gglob$ the global viscosity parameter, and $\vec{v}$ the absolute velocity of the particle.
These damping parameters, $\gb$, $\gp$, and $\gglob$, are non-zero during system preparation (discussed below) but are zero during simulations of shock.
\change{This implies we specifically do not evaluate or study energy dissipation during shock.}
\newline

Dimensionless quantities are obtained by taking the nodal diameter $d$, mass $m$ and time $\tau = \sqrt{m/\kb}$ as the length, mass and time scales, thereby defining the energy scale $\kb d^2$. 
Note that the diameter and mass of a node do not correspond to the diameter and mass of a granular body, which are each composed up of many computational nodes.
\change{These quantities are used when defining shock speeds, timestep, errors, confining pressures and distances throughout the analysis below.}
\change{
The evolution of the system is obtained by explicit time integration of the dynamics of all nodes using the velocity-Verlet algorithm; a fraction $\Delta t = 0.1 \tau$ is used as the simulation timestep to ensure numerical stability and good time resolution.} 
\change{Additionally, a shock simulation run on a significantly smaller timestep ($\Delta t = 0.01 \tau$) shows negligible change in the measured quantity wave speed, providing evidence our selected timestep is sufficiently small for converged quantities.}
Analyses are performed using the molecular dynamics software LAMMPS \cite{Thompson_2022}.

\subsection{\label{sec:sub:materials_methods:sample_prep_load} Sample Preparation and Impact Loading}


\subsubsection{Grains construction} \label{sec:sub:sub:bpm_generation}

The BPM grains are generated following an approach similar to that detailed in Ref. \cite{Clemmer_2024}. 
An isotropic random close packing of minimally-overlapping computational nodes at a packing fraction of 64\% is generated inside a large cubic periodic is used as a basis to fill grains with nodes. 
Grains are formed by selecting nodes whose coordinates $\Xvec=(x,y,z)$ are located in the interior of the grain, defined by a function $g(\Xvec)\leq 0$. 
For a sphere of radius $R$ centered at the origin:
\begin{equation}
g_{\rm sphere}(\Xvec) = x^2+y^2+z^2 - R^2 \leq 0
\label{eq:g_sphere}
\end{equation}
and for a cube of side length $S$ centered at the origin:
\begin{equation}
g_{\rm cube}(\Xvec) = \max\left(|x|,|y|,|z|\right) - S/2 \leq 0
\label{eq:g_cube}
\end{equation}

\begin{figure}[!hbtp]
\centering
\subcaptionbox{\label{fig:sub:bpm_grains:sphere}}{
   \includegraphics[keepaspectratio=true, height=0.22\textwidth]{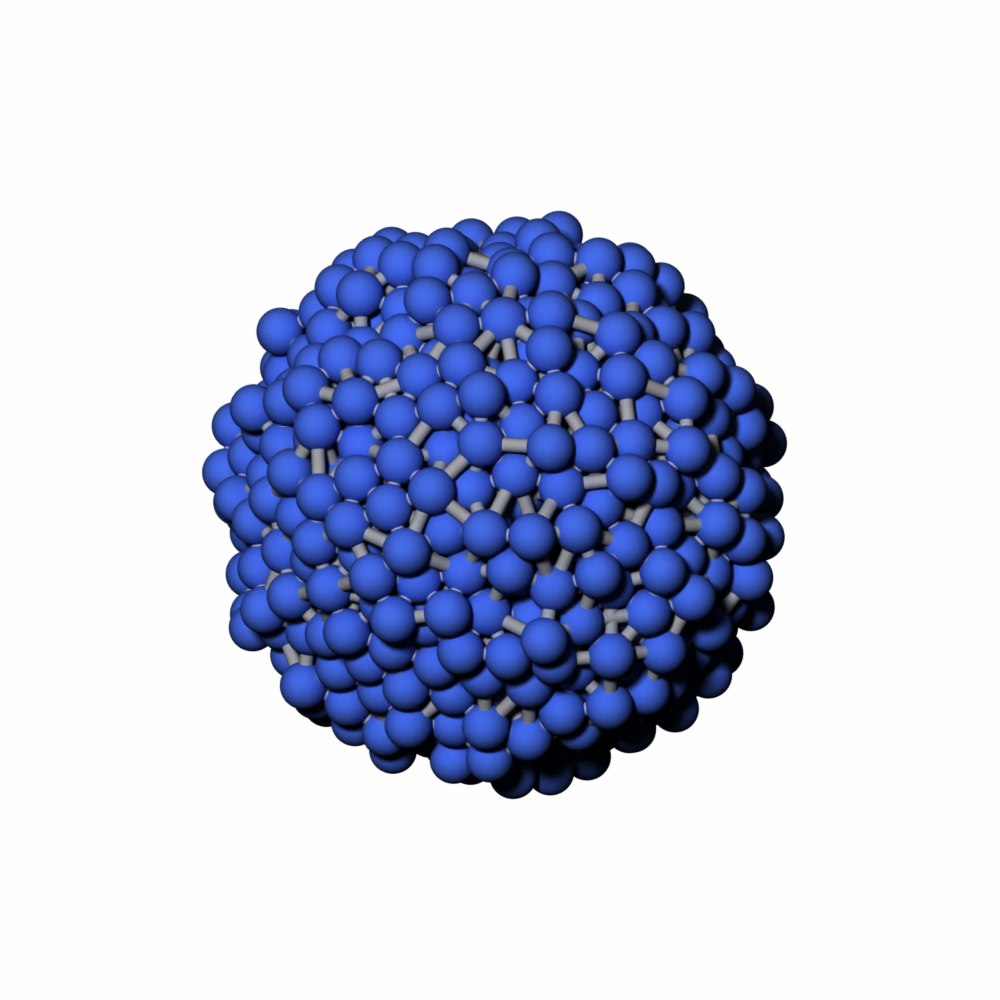}
   }
\subcaptionbox{\label{fig:sub:bpm_grains:cross}}{
   \includegraphics[keepaspectratio=true, height=0.22\textwidth]{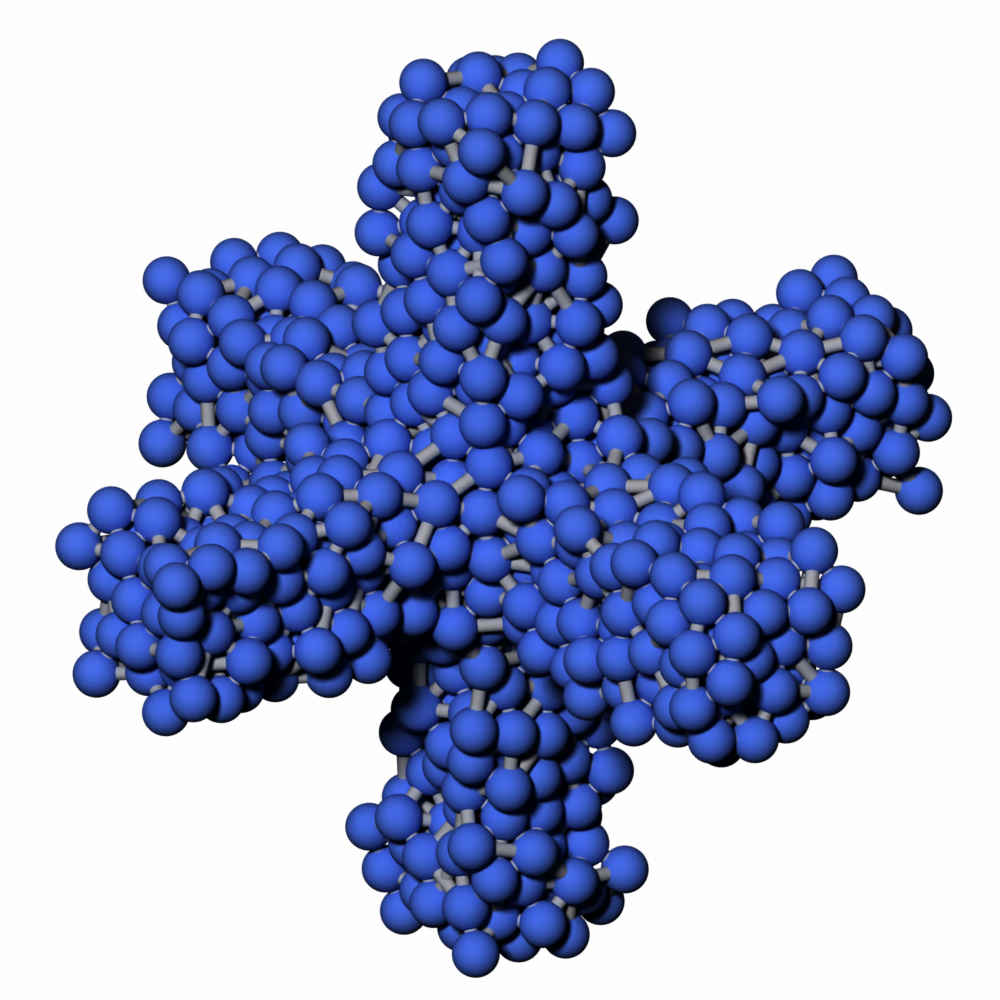}
   }
\subcaptionbox{\label{fig:sub:bpm_grains:johnson}}{
   \includegraphics[keepaspectratio=true, height=0.22\textwidth]{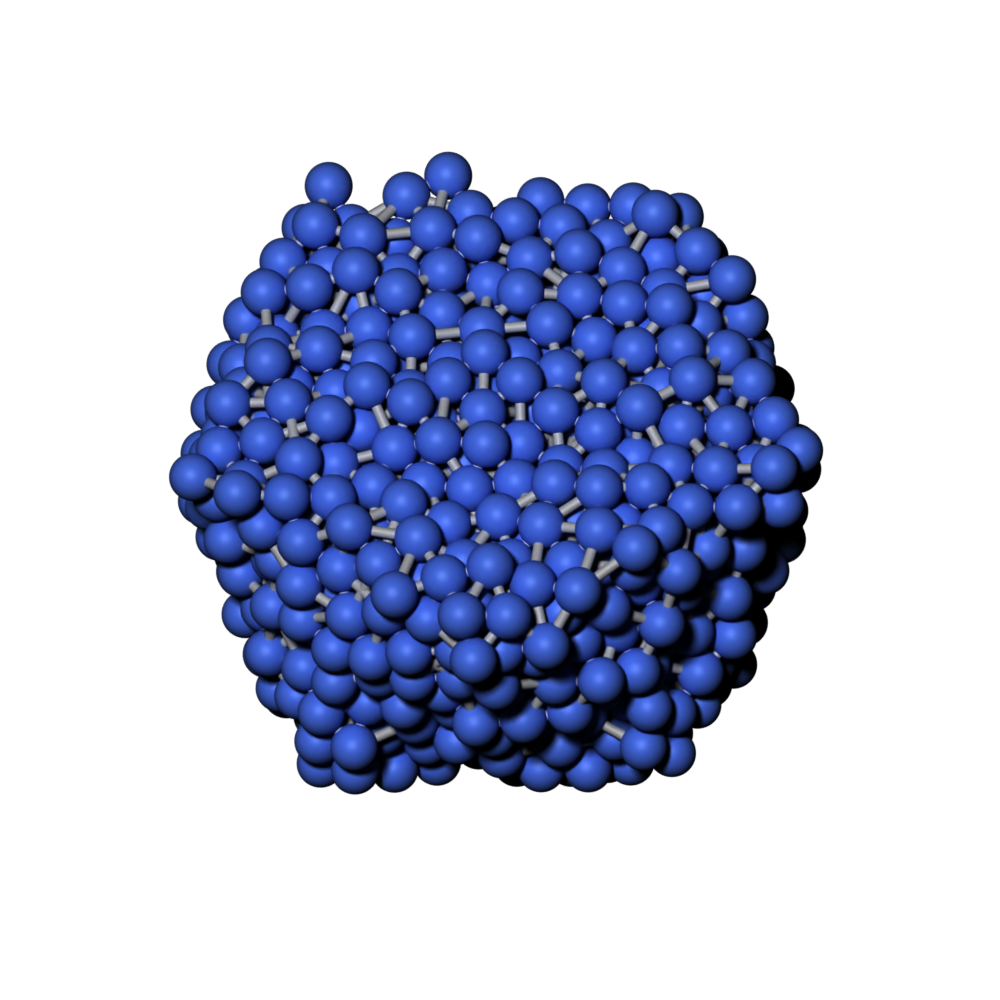}
   }   
 \caption{Constructed grains: (a) sphere, $\Np = 1001$ nodes and 6382 bonds (b) cross, $\Np=1020$ nodes and 5,584 bonds \change{and (c) Johnson 62 solid, $\Np=1011$ nodes and 6310 bonds.}}
\label{fig:bpm_grains}
\end{figure}

In the present work, two specific shapes are investigated \change{in detail}: (i) spheres ($R=5.83d$), and (ii) crosses, obtained by selecting nodes within five adjacent cubes ($S=4d$) in three orthogonal directions (Figure \ref{fig:bpm_grains}) \change{for a total of 13 cubes}, also known as hexapods, \change{a widely studied granular shape with interesting packing properties due to interlocking \citep{tran2024contact, cantor2022bespoke, bares2017structure, dierichs2021designing}}.
The sphere radius is chosen such that it is approximately equivalent volume to the crosses.
Spheres allow simple analyses and comparison to the relevant DEM literature, while crosses introduce complexity with non-convex shapes, multiple grain-to-grain contacts, and possible inter-locking. 
\change{To help isolate the impact of convexity vs. other shape characteristics on shock behavior, a third shape, the Johnson 62 solid or a Metabidiminished isosahedron, is briefly considered.
This is a highly angular and convex shape with a similar aspect ratio to spheres and tends to remain disordered under jamming \citep{damasceno2012predictive}. 
Thus, studying shock using this morphology helps isolate the effects of grain angularity on shock propagation.
The Johnson solid is also generated with the same volume as the other two shapes.}

Once the nodes are selected to form a grain, all pairs of nodes within a distance of $1.5d$ are connected with a bond, resulting in either approximately 12.4 bonded neighbor per particle in spherical grains and 11 in the cross grains. 
\change{The difference in the number of bonds reflects the difference in surface area between the shapes.}
The equilibrium length $\req$ is taken equal to the initial distance between the bonded particles so there are initially no forces within a grain.
Due to the generation protocol, grains have an irregular ``bumpy'' surface. 
This geometric roughness provides resistance to tangential, rolling and twisting motion \citep{Clemmer_2024}, akin to frictional forces in DEM, but is not dissipative when $\gp=0$.

\subsubsection{Granular Assembly and Jamming} \label{sec:sub:sub:assembly_jamming}

First, the monodisperse grains are assembled into a loose, isotropic packing.
A simulation box of aspect ratio 8:1:1 is created with periodic boundary conditions in the short directions, and frictionless confining walls in the long direction. 
The repulsive particle-wall interaction is identical to the pairwise interaction (\ref{eq:fp}). 
4,096 grains are deposited in the box, located on a partially-filled cubic lattice with random orientation and no initial overlap.
The grains are then assigned random velocities and allowed to mix for a fixed duration with no damping ($\gb=\gp=\gglob=0$). 
The system is then suddenly quenched by zeroing the velocity of all particles. 
The box is then slowly compressed to a target volume fraction $\phiL$ well below jamming $\phiJ > \phiL$. 
A value of $\phiL=0.45$ is used for spheres \change{and Johnson solids}, and \change{$\phiL=0.3$} for crosses; reflecting the lower jamming packing fraction for crosses. 
The grains relax at the target packing fraction to remove any overlaps potentially accrued during the compression phase. 
The system is quenched one last time at the end of the relaxation phase, creating a loose isotropic assembly of  minimally contacting grains at a near zero pressure. \newline

\begin{figure*}[!hbtp]
   \centering
   \subcaptionbox{\label{fig:sub:jammed_spheres}}{
      \includegraphics[keepaspectratio=true, width=0.45\textwidth]{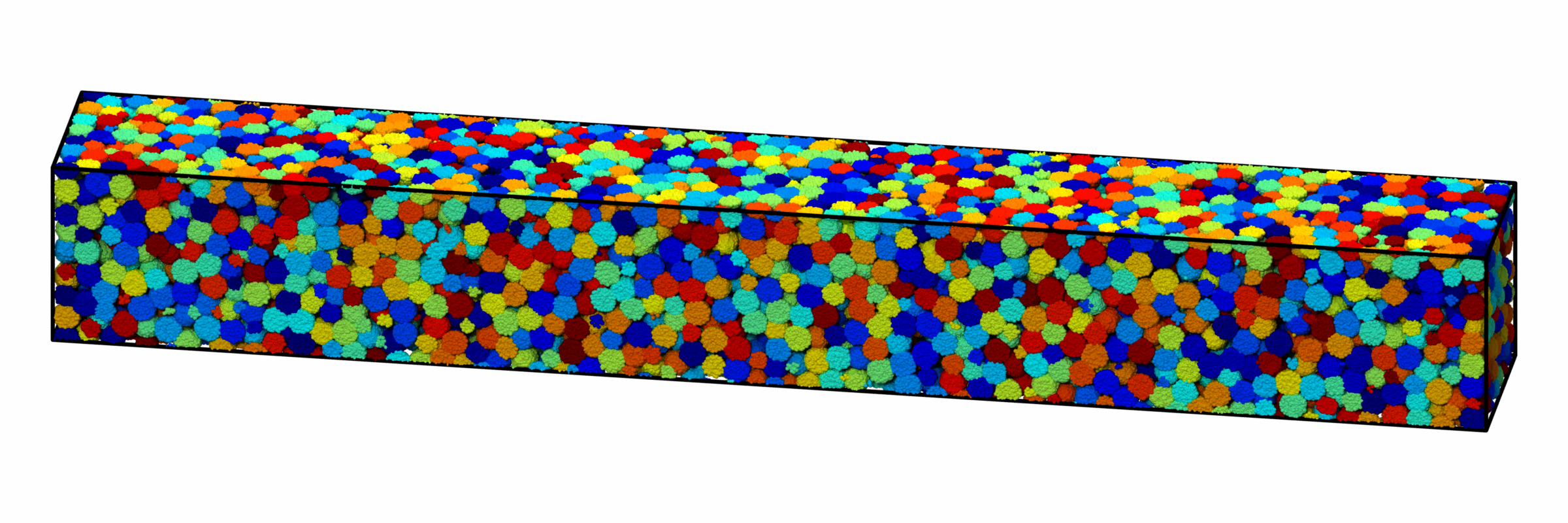}
      }
   \subcaptionbox{\label{fig:sub:jammed_plusses}}{
      \includegraphics[keepaspectratio=true, width=0.45\textwidth]{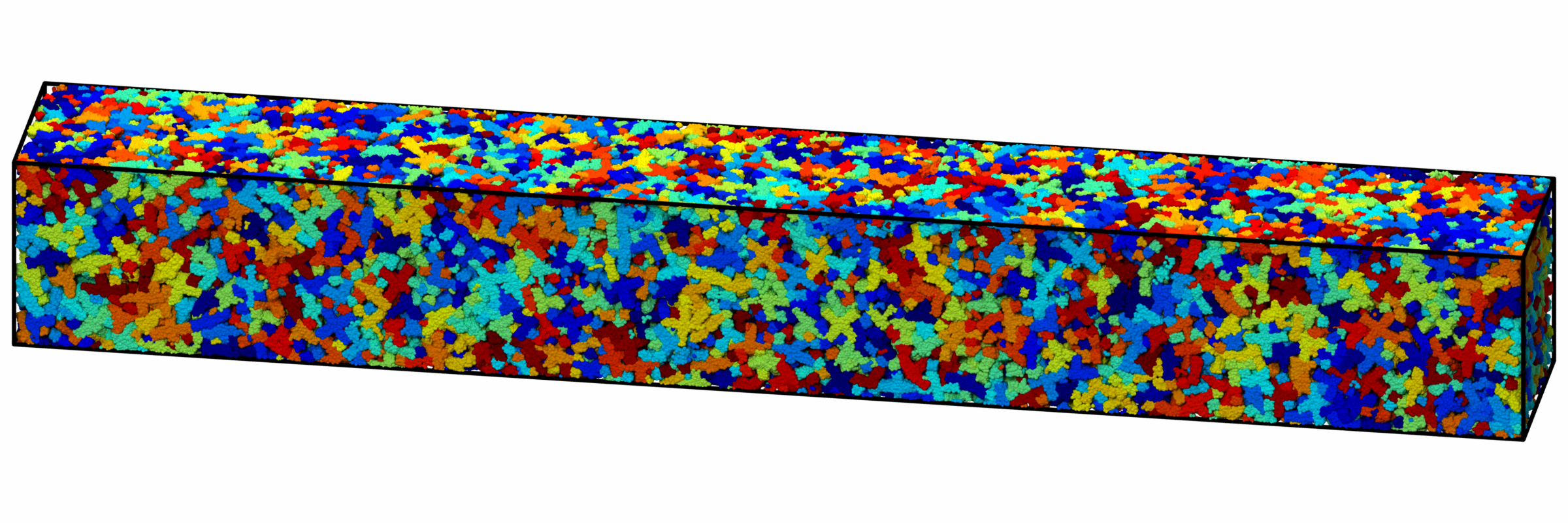}
      }
   \caption{Jammed configuration of (a) spherical and (b) cross shaped grains. Colors are used to distinguish between grains.}
   \label{fig:jammed_grains}
   \end{figure*}

Next, the loose assembly is compressed above the jamming transition to a prescribed pressure $\Pzero$ using a Berendsen barostat \change{\citep{berendsen1984molecular}}. 
Obtaining a near-static granular assembly using an inherently dynamic method such as BPM or DEM requires strict conditions to ensure that any residual fluctuations do not interact with or impede the simulations results. 
In accordance with \citet{Agnolin_Roux_2007_part1}, the following thresholds on pressure, residual force, and kinetic energy are used to assert equilibrium:
\begin{itemize}
\item the relative error on the prescribed pressure $\Pzero$ is smaller than $10^{-4} \kb /d$.
\item the maximum residual force on any particle is below $10^{-4} \Pzero L^2$, with the grain size $L=R$ for the spheres and $L=5S/2$ for the crosses.
\item the average kinetic energy per grain is below $10^{-7} \Pzero L^3$.
\end{itemize}
To equilibrate, subcritical bond and pairwise damping ($\gb=1.5 m/\tau$, $\gp=3 m/\tau$) is used on all particles, as well as small amount of global damping ($\gglob = 0.1m/\tau$) on particles belonging to rattlers (BPM grains having no contact with other grains).
Once all thresholds are met, the barostat is stopped (i.e., the box size is fixed) and the system is quenched by zeroing the velocity of all the particles. 
This provides highly stable, near-static granular assemblies very close to the prescribed pressure $\Pzero$. 
Four different assemblies are generated and jammed for repeatability at a given pressure $\Pzero$. 
The following pressure levels are investigated: $\Pzero=10^{-5}$, $10^{-4}$, $10^{-3}$ and $10^{-2} \kb / d$.
Images of the jammed systems are shown for spheres and crosses in Figure \ref{fig:jammed_grains}.
\change{This process results in a box that is approximately 8 spherical grain diameters in the short dimension at all pressures to minimize potential finite-size effects while the long dimension is around 64 diameters which was sufficiently large to resolve a steady wave propagation while limiting the total number of particles and computational cost \citep{goodrich2014jamming}}.



\subsubsection{Impact Loading} \label{sec:sub:sub:impact}

In this study, two types of loading are considered: continuous and impulse loading.
No damping is used during either loading protocol ($\gb=\gp=\gglob=0$). 
By removing damping, one can track the dispersion of energy inside the material in the absence of any energy dissipation. 
Although actual materials would undergo plasticity, damage, and fracture, this investigation allows one to single out the role of elastic deformation and the discrete microstructure of granular materials in dispersing the energy of the shock. 

For continuous loading, the jammed granular assembly is subject to impact following the methodology by \citet{Gomez_2012_PRL} in studies of DEM systems. 
One of the end walls is continuously displaced at constant speed while the other wall is fixed, triggering the propagation of a wave through the granular material. 
Values of wall speeds $\vwall=10^{-5}$, $10^{-4}$, $10^{-3}$, $10^{-2}$, $10^{-1}$, $2\times 10^{-1}$, $3\times 10^{-1}$, $4\times 10^{-1}$, $5\times 10^{-1}$, and $6\times 10^{-1}$ $d/\tau$ are considered to assess the response across different regimes, i.e., from a linear acoustic regime expected at lower wall speeds to a non-linear supersonic shock regime at high wall speeds. 
This protocol is first used to measure the relation between wall and shock speed.

In the second protocol, impulse loading is used to study the decay of propagating waves in the sample.
Impulse shock simulations are performed by stopping the moving wall and maintaining it at a fixed position once the mechanical work performed per unit area of material reaches a given input energy of $W=2\kb$.

To monitor the effects of either loading protocol, 1-dimensional time profiles of the velocity, pressure, and volume fraction in the material are established by averaging these quantities in 1,000 equidistant bins in the long dimension of the simulation box. 
To calculate a velocity profile, the velocity of every node within a bin is averaged. 
Pressure is computed from the volume average of the virial stress. 
For the volume fraction, the initial (undeformed) volume of each grain $\Vg$ is assumed to be equally distributed between all its $\Np$ constitutive nodes. 
\change{Deformation of grains is then accounted for by scaling this initial volume per node by the average cube stretch $\overline{(r/r_\mathrm{eq})^3}$ of all bonds attached to a node. 
The volume fraction is then obtained by summing the volume per node $\sum \Vg / \Np \overline{(r/r_\mathrm{eq})^3}$ across all nodes in the bin and dividing it by the volume of the bin.}



\section{Results} \label{sec:results}

\subsection{Continuous Shock Loading}\label{sec:sub:results:shock_general} 

\begin{figure}[!hbtp]
\centering
\includegraphics[keepaspectratio=true, width=0.45\textwidth]{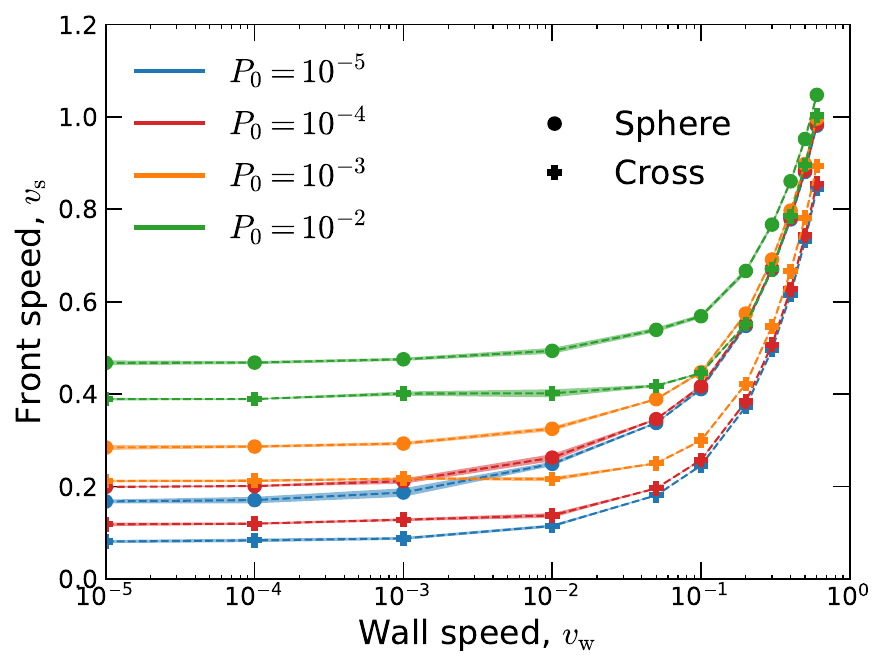}
\caption{Speed of the shock front as a function of wall speed at different pressures. Error bands representing $\pm$2 standard errors computed over the 4 realizations are included but difficult to see due to the small variation in measured values. \change{Shock speed results for the Johnson solid have been neglected for clarity, but are summarized in Figure \ref{fig:sound_speed}}.}
\label{fig:front_speed}
\end{figure}

\change{The velocity of the propagating 1-dimensional front $\vs$ generated by the moving wall contains the information necessary to identify the speed of sound and shock regime in the granular solid \cite{Gomez_2012_PRE}.}
As the front propagates, material transitions from the initial (jammed at rest) state to the shocked state at velocity $v_w$. 
The position of the front is obtained by identifying the location where the velocity first increases to a chosen value of $0.05 \vwall$. 
This position evolves linearly with time, as expected, giving a measurement of $\vs$ for each pressure level $\Pzero$ and wall speed $\vwall$ (Figure \ref{fig:front_speed}).
For low wall speeds, the noise in the velocity data may be comparable to the threshold value of $0.05 \vwall$, rendering the above method ineffective at detecting the location of the front. 
In these cases, the propagation of the wave front is alternatively tracked at various fixed positions along the domain by identifying when the rate of change in the local velocity is maximized.

\begin{figure}[!hbtp]
\centering
\includegraphics[keepaspectratio=true, width=0.45\textwidth]{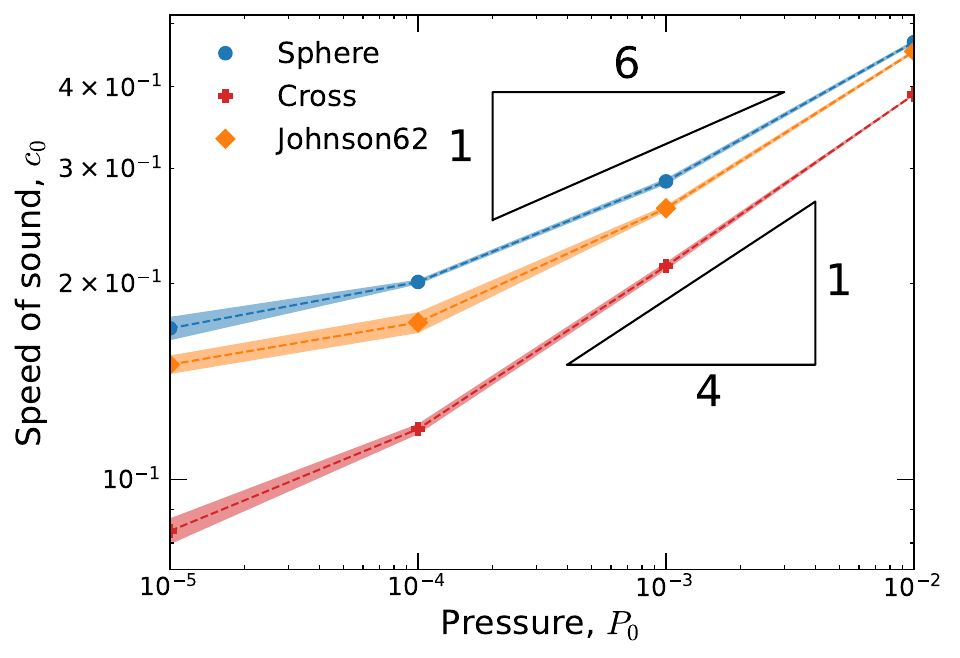}
\caption{Speed of sound as a function of the confining pressure. Error bands representing $\pm$2 standard errors computed over the 4 realizations.}
\label{fig:sound_speed}
\end{figure}

As the speed of the wall decreases, the speed of the front approaches a constant equal to the speed of sound in the granular material $\czero = \vs(\vwall\rightarrow 0)$ (Figure \ref{fig:sound_speed}). 
At a given pressure, the speed of sound is lower in the granular material made up of crosses. 
This implies the packing of crosses is less stiff, which likely reflects their smaller packing fraction and the more flexible geometry of the elongated grains, rendering them less effective at transmitting stress waves compared to spheres.
The compliance of the granular medium is further discussed in section \ref{sec:sub:dispersion:compliance}.
The pressure-dependence of the speed of sound also differs between both particle shapes.

For spheres, the growth of the speed of sound with pressure is consistent with the expected Hertzian scaling $\czero \propto \Pzero^{1/6}$, albeit with deviation at both low and high pressure. 
The slight departure at high pressure may be explained by the increase in coordination number \cite{Makse_1999}; the constant Hertzian scaling reported by \cite{Gomez_2012_PRE, Gomez_2012_PRL} may also be due to the system being frictionless and 2-dimensional, leading to a high initial coordination which does not significantly increase with pressure \citep{Silbert_2010} and misses the previously described effects.
The low pressure tail may be explained by both the deformation of the BPM grains and the bumpiness of their surface which is expected to cause deviation from Hertzian forces, and affect compressibility of the assembly at low pressure. 
This is supported by the fact that similar low-stress plateaus in the bulk modulus are observed for smooth BPM spheres \citep{Clemmer_2024}, but not for low-friction hard DEM spheres \citep{Agnolin_Roux_2007_part3, Somfai_2005} which maintain Hertzian scaling of $\czero \propto \Pzero^{1/6}$. 
This observation suggests that even in the hard particle limit, elastic deformability, i.e., Poisson's ratio of the grain, may be an important factor that is not adequately characterized by classical hard-sphere DEM, which ignores interactions between contact pairs.

For crosses, a faster scaling of pressure $\czero \propto \Pzero^{1/4}$ is measured. 
Following the scaling analysis of \citet{Gomez_2012_PRL}, if the elastic energy $E$ scales as $E \propto \delta^\alpha$, and the volume change of the domain $dV \propto \delta$ scales linearly with the representative overlap between the grains $\delta$, the speed of sound can be shown to scale as $\czero \propto \sqrt{\partial^2 E / \partial V^2} \propto \Pzero^{(\alpha-2)/(2\alpha-2)}$. 
For the Hertzian value of $\alpha=5/2$, the scaling of $\czero \propto \Pzero^{1/6}$ is recovered. 
The scaling $\czero \propto \Pzero^{1/4}$ observed for the crosses corresponds to $\alpha=3$, a value similar to that of the indentation of a cone tip into an elastic half-space \citep{SNEDDON196547}, which is coincidentally consistent with the sharp edges of this grain shape.
\change{It is found that $c_0$ values and scaling for the Johnson solid are very close to that of the sphere, albeit slightly lower. 
This suggests the change in wave speed between spheres and crosses is primarily due to other morphological differences than angularity (such as convexity).
Ruling out the effect of angularity, the rest of the study focuses on spheres and crosses, leaving further investigations into other morphologies for future work.}


\subsection{Impulse Loading of Conservative Granular Medium}


\subsubsection{Compliance and Rate Stiffening} \label{sec:sub:dispersion:compliance}

\begin{figure}[!hbtp]
\centering
\includegraphics[keepaspectratio=true, width=0.45\textwidth]{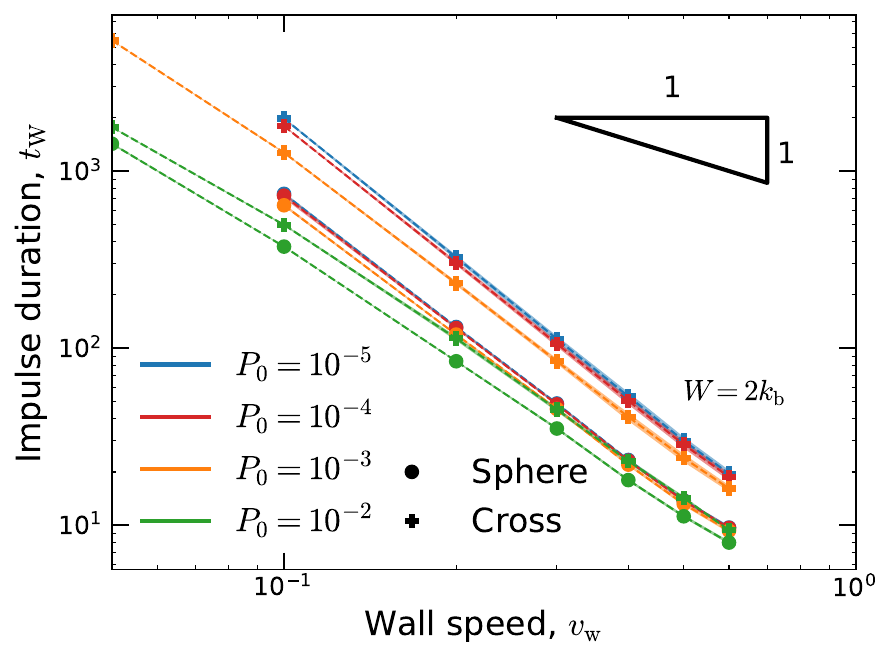}
\caption{Duration of the impulse as a function of wall speed at different pressures. Error bands representing $\pm$2 standard errors computed over the 4 realizations.}
\label{fig:impulse_duration}
\end{figure}

At a given impulse speed $\vwall$, it takes a longer time and a larger displacement to input a given energy $W$ in a granular materials with lower density and lower stiffness, similar to continuum media.
The compliance of the material can therefore be characterized by the duration $\tW$ of the impulse (Figure \ref{fig:impulse_duration}). 
For a rate-independent material, the input energy is only a function of the distance traveled by the wall $\lW$ and the impulse duration $\tW$ must be inversely proportional to the impulse velocity such that $\lW = \tW \times \vwall$.
The scaling of the impulse duration with wall velocity is much larger than unity, indicating a rate-dependent response of the material and stiffening of the material at high velocity.
The distance traveled by the wall also decreases with increasing wall speed, with values smaller than $\lW < 10 \ d$ computed for $\vwall > 0.3 \ d / \tau$.
This distance is roughly equal to the size of a single BPM grain, indicating that at high speeds, the rate dependence is likely the result of localized grain deformation and inertia, rather than intergranular interactions and rearrangement.
The impulse duration in crosses is up to 2 to 3 times longer than in spheres, indicating higher compliance of the crosses.

\subsubsection{Energy Partition}

\begin{figure}[!hbtp]
\centering
\includegraphics[keepaspectratio=true, width=0.45\textwidth]{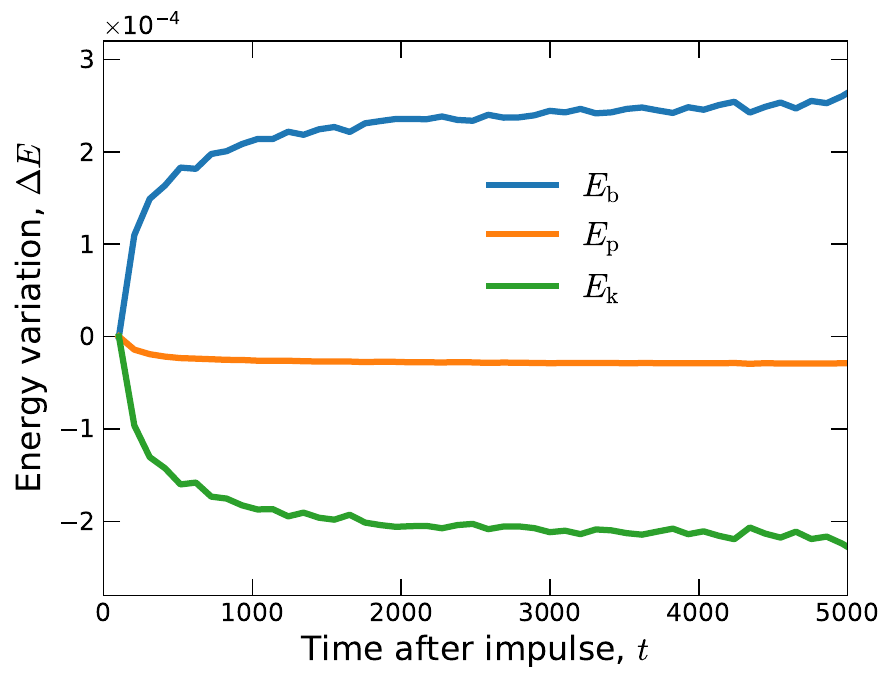}
\caption{Breakdown of energy variation after the impulse for the crosses at $\vwall = 0.6$ $d/\tau$, $W=2$ $\kb$ and $\Pzero = 10^{-5}$ $\kb / d$.}
\label{fig:energy_variation_impulse}
\end{figure}

\begin{figure}[!hbtp]
   \centering
   \includegraphics[keepaspectratio=true, width=0.50\textwidth]{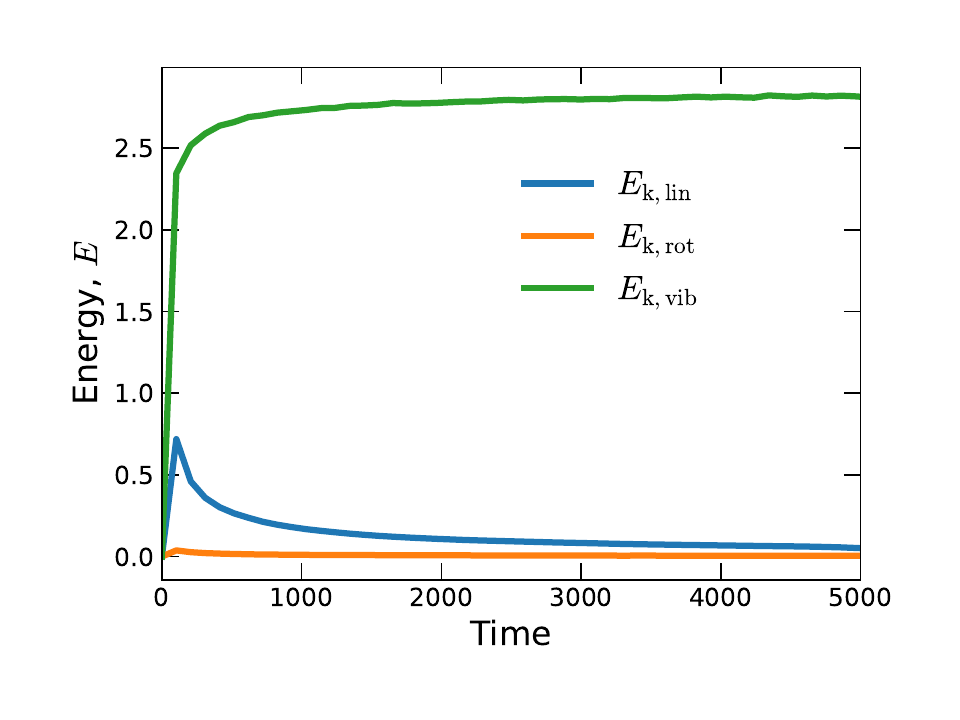}
   \caption{Breakdown of kinetic energy components: linear rigid motion $E_{\rm k,  lin}$, rotational $E_{\rm k, rot}$ and bond vibration $E_{\rm k, vib}$ at  $\vwall = 0.6$ $d/\tau$, $W=2$ $\kb$ and $\Pzero = 10^{-5}$ $\kb / d$ for crosses}
   \label{fig:microscopic_energy_breakdown}
\end{figure}

Since interactions are conservative, the partition of energy in the system can be tracked to better understand how granular materials respond to shock. 
Variation in the kinetic energy $E_{\rm k}$, bond energy $E_{\rm b}$ (elastic deformation), and pair energy $E_{\rm p}$ (or the energy associated with grain-grain contacts) after the impulse is presented in Figure \ref{fig:energy_variation_impulse} for one given sample; noting that qualitatively similar responses are seen across wall speeds and grain shapes.
The large decrease in kinetic energy and the corresponding increase in potential bond energy characterizes elastic vibration inside of the grains termed ``ringing''.
The slight decrease in potential pair energy indicates grain rearrangement associated with decreasing contact forces.
This can be further demonstrated by breaking down the kinetic energy into its translational, rotational, and vibrational parts as derived in Sec. \ref{sec:energy_deriv}. 
Figure \ref{fig:microscopic_energy_breakdown} shows that the energy initially goes primarily into linear velocity and intragranular bond vibration during impact, with a small amount going into rotational motion that is quickly arrested.
As the shock propagates, rigid motion kinetic energy decreases while ``ringing'' energy increases. 
This behavior obtained from deformable BPM grains is anticipated to be markedly different from hard sphere DEM where the kinetic energy may only be carried by translational and rotational degrees of freedom of the grains since bulk elastic deformation is not represented.
The evolution of the energy partition reveals the dispersion of the input energy from a highly concentrated impulse, to a diffuse state with vibrating grains unable to perform significant amount of macroscopic mechanical work.

\subsubsection{Impulse Decay}

\begin{figure}[!hbtp]
\centering
\includegraphics[keepaspectratio=true, width=0.45\textwidth]{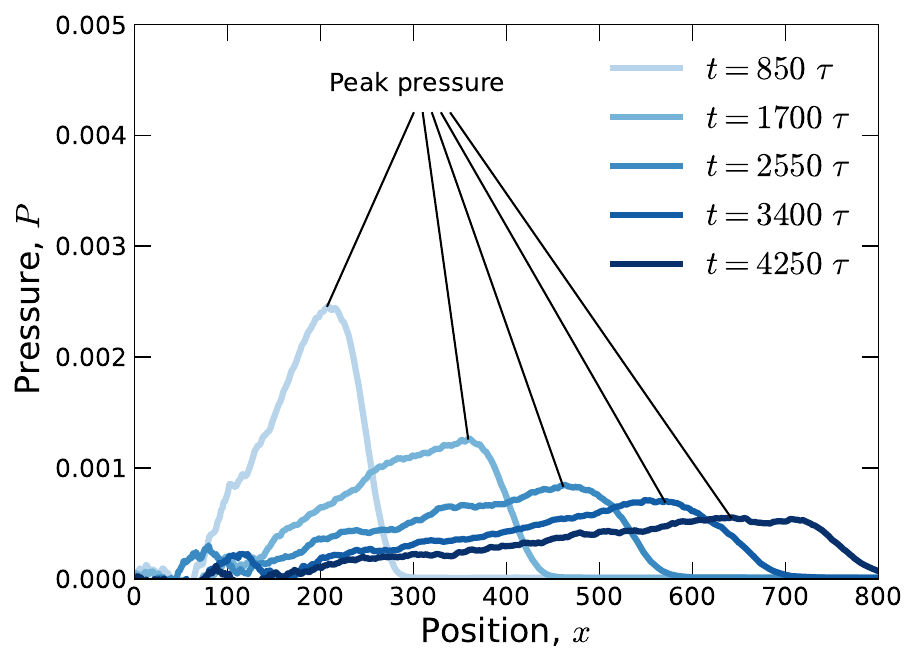}
\caption{Evolution of the pressure profile in crosses for the impulse ($W=2$ $\kb$) at $\vwall = 0.6$ $d/\tau$ and $\Pzero = 10^{-5}$ $\kb /d$.}
\label{fig:pressure_decay_time_profile}
\end{figure}

\change{
The propagation of the impulse energy in the granular system can be quantified by monitoring the scalar hydrostatic stress as a function of the distance from the initial wall position. 
Although the stress $\boldsymbol{\sigma}$ in the granular solid is tensorial in nature, we focus on the first invariant of the stress tensor, referred to as the pressure $P = - \mathrm{tr}(\boldsymbol{\sigma})$ herein.
Generally, we find the off-diagonal components of the stress tensor are negligible due to the frictionless walls and periodic boundary conditions, and that the transverse normal stresses (as well as the first normal stress difference) evolve similarly during wave propagation such that we expect other metrics would result in qualitatively similar results. 
}
To reduce noise from intra-granular fluctuations, pressure profiles are smoothed each timestep using a moving average with a filter width equal to 5\% of the box size (50 bins).
The evolution of the smoothed pressure profile along the box is shown in Figure \ref{fig:pressure_decay_time_profile}.

\begin{figure}[!hbtp]
\centering
\subcaptionbox{\label{fig:sub:decay_full:time}}{
   \includegraphics[keepaspectratio=true, width=0.45\textwidth]{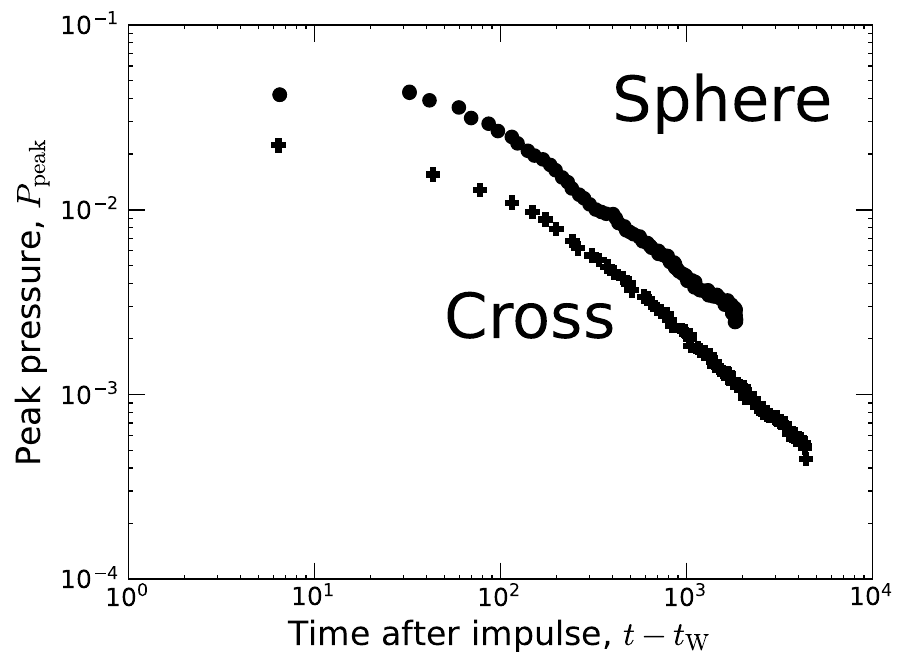}
   }\\
\subcaptionbox{\label{fig:sub:decay_full:space}}{
   \includegraphics[keepaspectratio=true, width=0.45\textwidth]{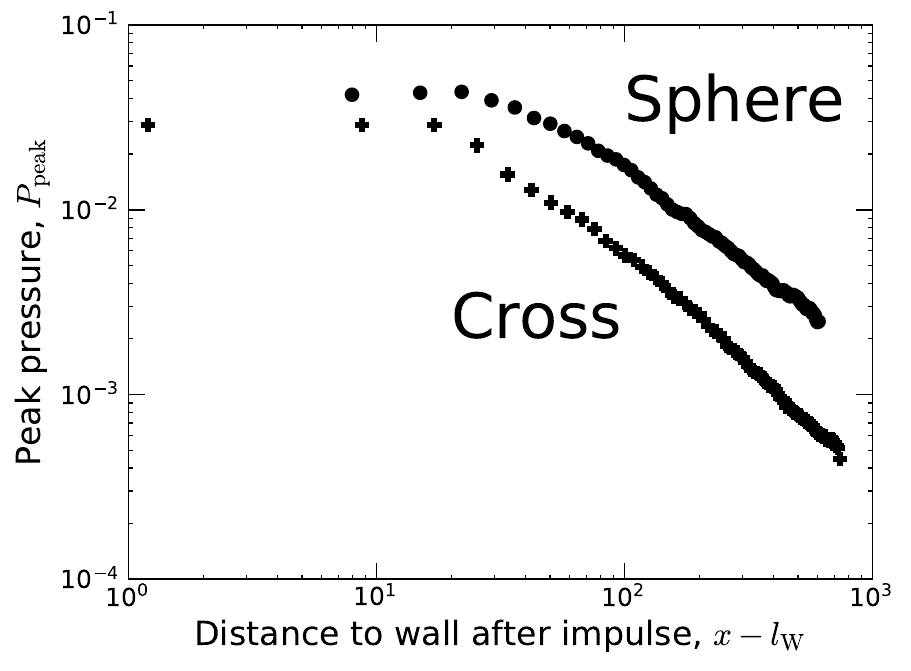}
   }
\caption{Peak pressure envelope for $W = 2 \kb$, $\vwall = 0.6$ $d/\tau$ and $\Pzero = 10^{-5}$ $\kb /d$: (a) temporal decay, (b) spatial decay.}
\label{fig:decay_full}
\end{figure}

For each bin of the 1-dimensional profile, we record the peak pressure $\Ppeak$ and velocity $\Vpeak$ and obtain their envelope over time and space (Figure \ref{fig:decay_full}); the velocity profile is qualitatively similar and not shown. 
The peak value shows a shallow initial decrease at short times / short distances, followed by a steady decay which culminates in a sharp drop.
The high initial values and slow decay may be explained by two main factors. First, as discussed in Section \ref{sec:sub:dispersion:compliance}, these measurements are taken very close to the moving wall over distances smaller than the size of one BPM grain, where strong inertial effects occur and are not representative of intergranular interactions. 
Second, until the wall stops at $\tW$, the impulse response is identical to that of the continuously moving wall (Section \ref{sec:sub:results:shock_general}).
As the front propagates faster than the moving wall (Figure \ref{fig:front_speed}), the material located between the moving wall and the front is in the high pressure shocked state, and small pressure gradients may explain the slower decay.

\begin{figure}[!hbtp]
   \centering
   \includegraphics[keepaspectratio=true, width=0.45\textwidth]{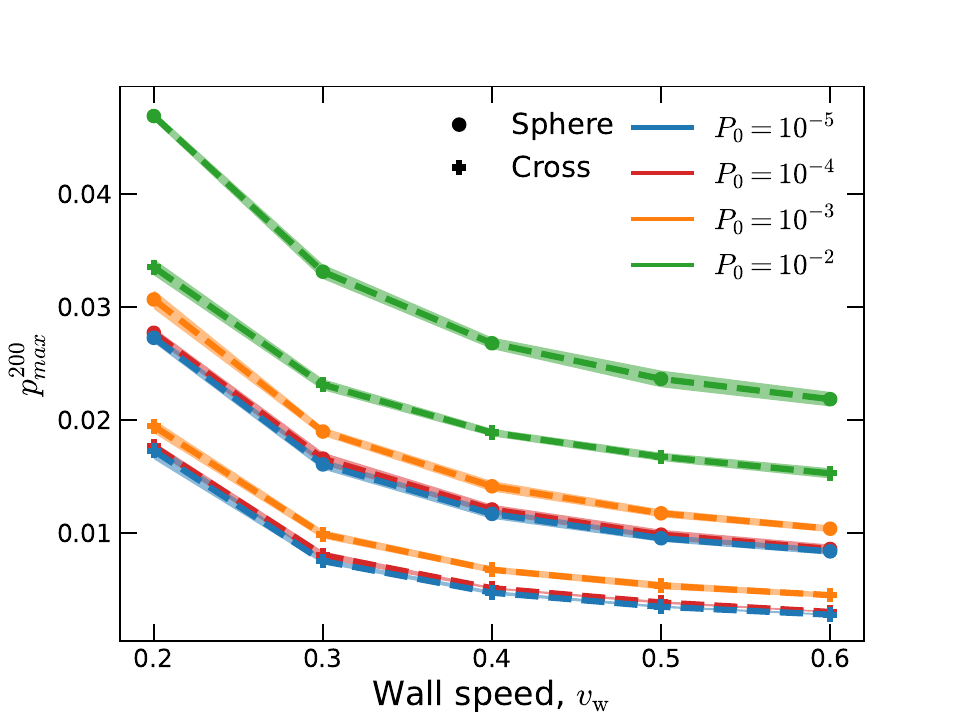}
   \caption{Maximum pressure measured at $x = 200 d$ ($p_{max}^{200}$) across all confining pressures $P_0$, wall speeds $v_{\rm w}$ and grain morphologies. Error bands represent $\pm$2 standard errors computed over the 4 realizations.}
   \label{fig:pressure_at_point}
\end{figure}

In order to compare the shock attenuation capabilities of both materials in different environments, we study the maximum pressure experienced by the material at a specified distance $x$ from the initial position of the wall, given by $p_{max}^x$. 
This is the maximum pressure that a component at this distance would experience, and therefore representative of how protected such component would be by the granular shock absorber. 
We pick the distance $x = 200 d$ (on the order of ten grain diameters) as our reference point, as this is close enough to the impacting wall that all waves pass through this point before simulations finish, yet far enough such that significant wave attenuation has occurred. 
Results are given in Figure \ref{fig:pressure_at_point}.
There are multiple trends of interest. 
First, the maximum pressures is generally higher at higher confining pressure $P_0$.
This can be explained by less energy going into grain rearrangement leading to lower initial dispersion.
Next, curiously the maximum pressure is lower for higher wall speed. 
While counterintuitive at-first, the energy plot given in Figure \ref{fig:microscopic_energy_breakdown} illustrates how for the higher speed impact, a significant fraction of energy is immediately converted into ringing during impact rather than linear shock velocity. 
For slower impact speeds, a higher fraction of the energy is initially converted into rigid motion energy and slowly disperses into ringing as the wave propagates. 
Finally, cross-shaped particles experience more shock attenuation than spherical ones. 
This is likely due to the lower packing density of the cross-shaped particles, thanks to the non-convex morphology. 
The increased void spacing leads to more wave-scattering, and subsequently shock damping. 
Further, the cross morphology is easier to compress than the spherical one, increasing the ease of transferring energy into ringing. 

\begin{figure*}[!hbtp]
   \centering
   \includegraphics[keepaspectratio=true, width=\textwidth]{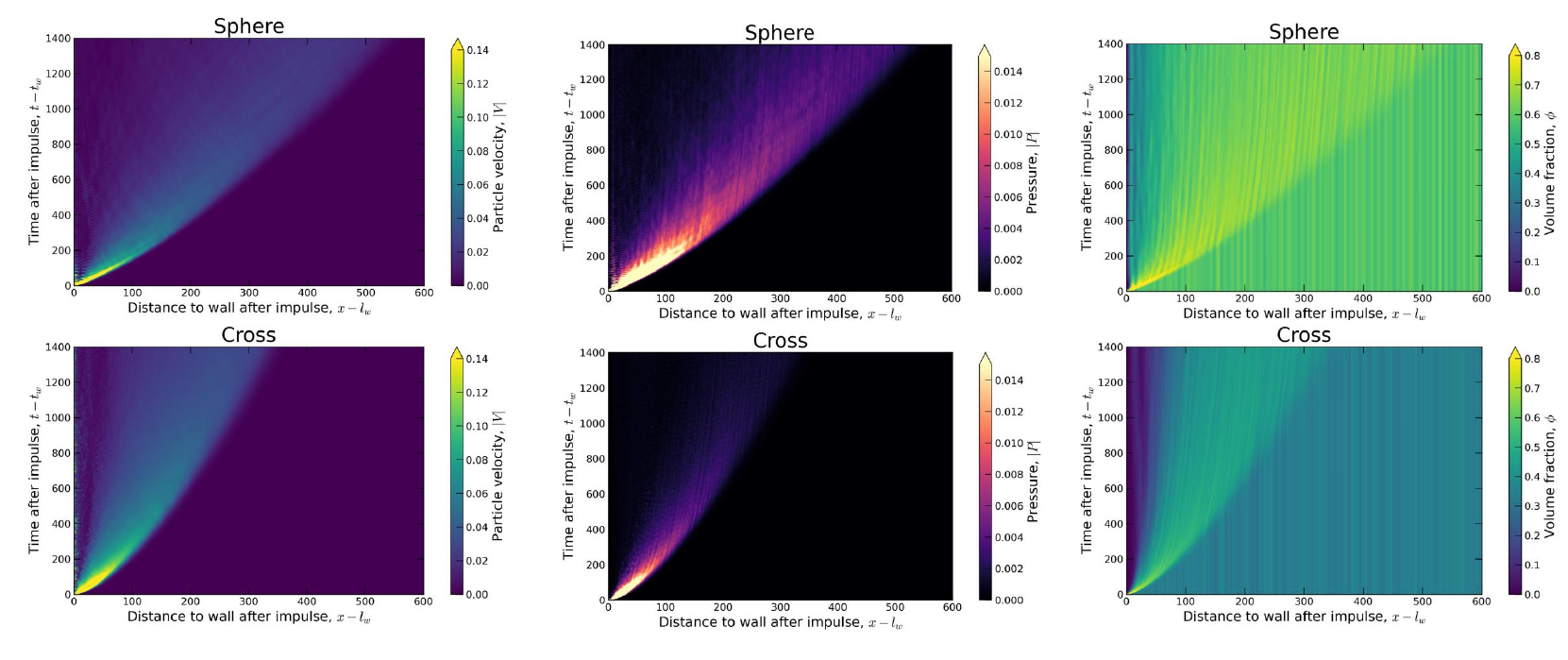}
   \caption{\change{Space-time plots showing different grain state variables for sphere and cross simulations for the impulse ($W=2$ $\kb$) at $\vwall = 0.6$ $d/\tau$ and $\Pzero = 10^{-5}$ $\kb /d$. Absolute values are used for velocity and pressure to avoid larger negative values due to jitter near walls obscuring results. Additionally, colorbar values are capped due to large values at early times obscuring smaller values at later times.}}
   \label{fig:xt_plots}
\end{figure*}

\change{The shock behavior can be understood holistically by examining space-time plots of the particle velocity in the long direction $V$, pressure $P$ and volume fraction $\phi$ (Figure \ref{fig:xt_plots}).
To avoid obscuring the decay of the wave at longer times and larger distances, the color scheme in these figures is capped below the true maximum velocity or pressure seen during the simulation.
The wave front at a given time can be identified by the large drop across space in velocity, pressure and volume fraction. 
Here, the wave front has a higher initial deceleration in the crosses leading to the lower measured wave speed.
After this initial deceleration near the wall, the front speed remains relatively uniform for both shapes, however it does continue to decrease as the wave propagates. 
The plots also demonstrate how areas behind the wave front maintain elevated velocities and pressures after the wave front passes through.
The velocity and pressure continues to decrease in these regions over time as grain motion tends towards uniform ringing. 
Finally, the plots depict a region near the moving wall with reduced grain density. 
Insights from this time-space analysis can be used to build continuum-scale modeling approaches for granular shock as in \citep{rericha2001shocks, gray2003shock, gray2007weak}.
}

\section{Conclusions}
\label{sec:conclusions}
In this work, we investigated the shock absorption behavior of 3D elastic spherical and cross-shaped granular materials using a bonded particle method (BPM).
In addition to representing non-spherical geometries, this method allows simulations to explicitly capture elastic deformation of grains.
We considered an idealized scenario where energy-dissipative mechanisms were absent in order to isolate the contribution of particle geometry to shock attenuation.
For both shapes, grains were jammed into an elongated cuboid box.
Impact loading was applied by continuously moving a rigid wall in the elongated direction, and the speed of shock propagation was recorded.
It was observed that shocks generally move slower in cross-shaped particles over spherical, likely explained by the higher compliance and lower density of the cross-shaped grains.
The material was also subjected to short impulses to quantify the shock attenuation qualities of the different shapes.
Here, shock attenuation was generally greater in cross-shaped grains compared to the spherical ones.
Surprisingly, faster shocks experienced more initial attenuation, as did materials under lower confining pressures.
We also observed that the primary mechanism of shock attenuation was particle `ringing' where grains elastically vibrate, thereby  converting and storing macroscopic shock energy into localized modes, even in the absence of dissipative forces.
As a next step, one can study the impact of oscillatory waves in aspherical granular media, with an additional possible application in seabed acoustics \cite{clark2024explicit}. 
\change{It would also be valuable to study the tensorial granular stress state in greater detail, such as quantitatively measuring the individual evolution of the transverse and longitudinal stresses during shock propagation.}

\change{Additionally, such discrete level results can be related to or incorporated into continuum-scale models for more efficient simulations and understanding. 
Multiple studies have considered continuum theories of granular shock, using Navier-Stokes like equations \citep{rericha2001shocks}, hydraulic theory \citep{gray2003shock} and shallow-water like models \citep{gray2007weak}.
Our results show continuum properties of the static granular packings can be deduced from such BPM shock simulations for a given morphology.
These properties include density, compliance, dispersion and wave speed - information that can be used to inform rheological models of the material.
Future work could focus on building continuum theories of granular shock that incorporate parameters gleaned from BPM simulations, such that one can simulate macro-scale domains at reduced computational cost.  
}

This work represents an advance in the study of granular shock, in that it considers deformable and highly non-convex granular materials in 3 dimensions.  
We see evidence that non-convex shaped grains can act as superior shock absorbers to more traditional spherical particles under specific conditions.
The methods developed in our work can be used for rapid numerical prototyping of granular materials in shock conditions with a wide range of particle morphologies and material properties. 
Combined with granular topology optimization procedures, such as in Ref. \citep{macedo2023shape}, one can search for idealized grain shapes for shock absorption.
The complex shapes thereby determined can be produced thanks to advanced manufacturing techniques and used in an optimized granular shock absorber.    

\begin{acknowledgments}


This work is funded by the Advanced Simulation and Computing program.
Sandia National Laboratories is a multi-mission laboratory managed and operated by National Technology \& Engineering Solutions of Sandia, LLC (NTESS), a wholly owned subsidiary of Honeywell International Inc., for the U.S. Department of Energy’s National Nuclear Security Administration (DOE/NNSA) under contract DE-NA0003525. This written work is authored by an employee of NTESS. The employee, not NTESS, owns the right, title and interest in and to the written work and is responsible for its contents. Any subjective views or opinions that might be expressed in the written work do not necessarily represent the views of the U.S. Government. The publisher acknowledges that the U.S. Government retains a non-exclusive, paid-up, irrevocable, world-wide license to publish or reproduce the published form of this written work or allow others to do so, for U.S. Government purposes. The DOE will provide public access to results of federally sponsored research in accordance with the DOE Public Access Plan.

\end{acknowledgments}

\appendix

\section{Derivation of bonded-particle grain kinetic energy additive decomposition}
\label{sec:energy_deriv}
Here we demonstrate how the kinetic energy $E_{k}$ of a grain composed of bonded particles can be decomposed into a rigid linear velocity $E_{\rm k,  lin}$, linear rotation $E_{\rm k,  rot}$ and bond vibration $E_{k, vib}$.

Consider a set of $N$ material points of equal mass, position vectors $\vec{x}_i$ and velocity $\vec{v}_i = d\vec{x}_i/dt$. 
As mass is a constant, we will ignore it in the following derivations.
The position of the center of mass of the set is given by:
\begin{equation}
\vec{x}_G = \frac{1}{N} \sum_i^N \vec{x}_i
\end{equation}
and the velocity of the center of mass is obtained by taking the derivative:
\begin{equation}
\vec{v}_G = \frac{1}{N} \sum_i^N \vec{v}_i
\end{equation}

The velocity field of the set is broken down into a rigid body motion and a ringing motion:
\begin{equation}
\vec{v}_i = \vec{v}_G + \vec{\omega} \times (\vec{x}_i - \vec{x}_G) + \vec{v}_i^r
\end{equation}
with $\vec{\omega}$ the angular velocity, the symbol ``$\times$'' representing the cross product  and $\vec{v}^r$ the ringing velocity. By definition, the angular velocity field has zero linear momentum:
\begin{equation}
\sum_i^N \vec{\omega} \times (\vec{x}_i - \vec{x}_G)  = 0
\end{equation}
Likewise, the ringing velocity field characterizes the non-rigid motion so that it must have zero linear momentum and zero angular momentum around the center of mass of the set, i.e.:
\begin{equation}
\sum_i^N \vec{v}^r_i = 0
\end{equation}
and
\begin{equation}
\sum_i^N (\vec{x}_i - \vec{x}_G) \times \vec{v}^r_i = 0
\end{equation}

The total kinetic energy of the system is given by:
\begin{multline}
E_k = \frac{1}{2} m \sum_i^N \vec{v}_i \cdot \vec{v}_i \\ = \frac{1}{2} m \sum_i^N \left(\vec{v}_G + \vec{\omega} \times (\vec{x}_i - \vec{x}_G) + \vec{v}^r_i\right) \cdot \\ \left(\vec{v}_G + \vec{\omega} \times (\vec{x}_i - \vec{x}_G) + \vec{v}^r_i \right)
\end{multline}

From the above definitions, all the cross terms cancel out:

\begin{equation}
   \sum_i^N \vec{v}_G \cdot \vec{v}^r_i = \vec{v}_G \cdot \sum_i^N \vec{v}^r_i = 0
\end{equation}

\begin{equation}
\sum_i^N \vec{v}_G \cdot [\vec{\omega} \times (\vec{x}_i - \vec{x}_G)] = \vec{v}_G \cdot \sum_i^N  \vec{\omega} \times (\vec{x}_i - \vec{x}_G) = 0
\end{equation}

\begin{equation}
\sum_i^N  \vec{v}^r_i \cdot [\vec{\omega} \times (\vec{x}_i - \vec{x}_G)] = \vec{\omega} \cdot \sum_i^N  (\vec{x}_i - \vec{x}_G) \times \vec{v^r_i} = 0
\end{equation}

so that the total kinetic energy is simply the sum of the linear, angular and ringing energy:
\begin{multline}
E_k = \frac{1}{2} \sum_i^N \left( \|\vec{v}_G\|^2 + \| \vec{\omega} \times (\vec{x}_i - \vec{x}_G)  \|^2 + \| \vec{v}^r_i \|^2 \right) = \\ E_{\rm k,  lin} + E_{\rm k,  rot} + E_{\rm k, vib}
\end{multline}

\bibliography{shape_shock}

\end{document}